\documentclass[10pt,a4paper]{article}
\ifdefined\pdfminorversion\pdfminorversion=7\relax\fi
\usepackage[T1]{fontenc}
\usepackage{newtxtext,newtxmath,microtype}
\usepackage[margin=23mm,top=20mm,bottom=21mm]{geometry}
\usepackage{amsmath,graphicx,booktabs,caption,xcolor,float}
\usepackage{pgfplots}
\usepgfplotslibrary{groupplots}
\usetikzlibrary{arrows.meta}
\pgfplotsset{compat=1.15}
\usepackage[hidelinks]{hyperref}
\usepackage[normalem]{ulem}
\definecolor{speedA}{HTML}{0072B2}
\definecolor{speedB}{HTML}{CA5818}
\definecolor{speedC}{HTML}{008164}
\definecolor{speedD}{HTML}{AA4D84}

\graphicspath{{figures-and-tables/}}
\hypersetup{pdftitle={An outdoor entanglement-based quantum link to a moving ground receiver},pdfauthor={Subhra Dey, Saumya Ranjan Behera, M. Ibrahim, S. Sujatha, Urbasi Sinha}}
\title{An outdoor entanglement-based quantum link to a moving ground receiver}
\author{Subhra Dey\textsuperscript{1}, Saumya Ranjan Behera\textsuperscript{1}, M.~Ibrahim\textsuperscript{1}, S.~Sujatha\textsuperscript{1} and Urbasi Sinha\textsuperscript{1,2,*}}
\date{}

\begin{document}
{\centering
{\fontsize{13.7}{16.5}\selectfont\bfseries\makeatletter\@title\makeatother\par}
\medskip
{\large\makeatletter\@author\makeatother\par}
\smallskip
{\small
\textsuperscript{1}Raman Research Institute, C.~V. Raman Avenue, Sadashivanagar, Bengaluru, Karnataka 560080, India\par
\textsuperscript{2}Department of Physics and Astronomy, University of Calgary, Alberta T2N 1N4, Canada\par
\textsuperscript{*}Correspondence to \href{mailto:usinha@rri.res.in}{usinha@rri.res.in}\par}}
\medskip

\begingroup
\fontsize{9}{10}\selectfont\setlength{\parskip}{2pt}\setlength{\parindent}{0pt}
\noindent Extending entanglement-based quantum key distribution to moving platforms requires maintaining an optical link along a continuously changing line of sight while preserving the polarization correlations between spatially separated photons. Although active pointing can compensate for the motion of the receiver, an important question is whether a polarization calibration performed at rest remains effective during motion. We investigate this question experimentally using a stationary source of polarization-entangled photon pairs and a self-contained moving receiver operating outdoors. One photon of each pair is measured locally, while its partner is transmitted over a free-space link to the receiver. A bidirectional beacon-assisted pointing system maintains optical alignment using motorised gimbal mirrors without the need for a separate fast-steering mirror. The receiver's polarization measurement bases are determined through two-photon quantum state tomography prior to motion and remain fixed throughout~each~pass. Across 160 acquisitions at eight mean receiver speeds ranging from 3.49 to 15.86~mm/s, we recorded 88.6 million sifted bits over 3,200~s of acquisition time. The mean sifted-key rates ranged from 20.69 to 34.74~kbit/s, with pooled quantum bit error rates (QBERs) between 6.95\% and 8.54\%. Despite appreciable short-term fluctuations in photon collection, the median sifted-key rate measured over 100~ms intervals remained within 6.6\% of the corresponding mean at every speed. Interestingly, in 18 of the 24 passes comprising multiple acquisitions, both the sifted-key rate and the QBER increased from the first to the last acquisition. These observations highlight the importance of independently assessing photon collection and polarization agreement in quantum communication links involving moving receivers.
\par
\endgroup

\section{Introduction}
The development of quantum communication networks extending beyond terrestrial optical fibre infrastructure has generated considerable interest in free-space quantum communication involving satellites, airborne platforms and mobile ground stations. A feature common to many of these configurations is the continuously changing line of sight between the communicating parties. Establishing and maintaining an optical link under such conditions requires the transmitting and receiving systems to track one another throughout the communication interval.

In polarization-based quantum key distribution (QKD) (such as BB84 \cite{BB84}, BBM92 \cite{BBM1992}, E91 \cite{Ekert1991}, B92 \cite{B92, qkdSim2020}), an additional requirement is to preserve the relationship between the polarization measurement bases at the two ends of the link. As the pointing system follows a moving platform, the orientations of the optical elements involved in beam steering change continuously. Depending on the optical configuration, these changes can influence the polarization transformation experienced by the transmitted photons. Even when the tracking system maintains photon collection, the polarization correlations relevant to key generation can therefore vary.

This distinction is particularly interesting in the context of entanglement-based quantum communication. For a maximally entangled pair of photons, a unitary transformation acting on the polarization of one photon leaves the individual polarization statistics unchanged while potentially modifying the correlations observed in joint measurements. Furthermore, the effect of such a transformation on the entangled state can, in principle, be reversed through an appropriate transformation on the partner photon, a symmetry investigated experimentally by Vermeyden et~al.~\cite{Vermeyden2015}. This symmetry underlies polarization compensation through a suitable choice of local measurement settings.

Significant progress has been made towards quantum communication involving moving platforms. Free-space QKD has been demonstrated between a stationary transmitter and a receiver mounted on a moving truck by Bourgoin et~al.~\cite{TruckQKD}, and subsequently with a receiver aboard an aircraft by Pugh et~al.~\cite{Pugh2017}, using prepare-and-measure protocols. The distribution of entanglement from moving platforms has also been demonstrated using satellites~\cite{Yin2017} and drones~\cite{Liu2021}, with satellite-based entanglement distribution subsequently enabling QKD between distant ground stations~\cite{Yin2020}.

A configuration of particular relevance to the present work involves a stationary entangled-photon source and a moving measurement station. Tannous~\cite{Tannous2023} investigated such a configuration in an indoor experiment using a receiver mounted on a linear rail and a reference-frame-independent protocol involving six polarization projections at the stationary end and four at the moving receiver. More recently, Tannous et~al.~\cite{Tannous2025} investigated hybrid polarization and time-bin entanglement over a moving free-space channel. These investigations have highlighted the importance of developing quantum communication protocols and experimental architectures that can accommodate changing reference frames.

In our earlier work, we proposed and experimentally demonstrated a polarization-basis compensation technique that uses quantum state tomography to determine suitable local measurement settings without requiring continuous polarization feedback~\cite{MUB:Chatterjee2023}. We subsequently implemented this technique in a stationary 50~m free-space--fibre quantum communication link, demonstrating operation under varying environmental conditions over a complete day--night cycle~\cite{50mFreeSpace2026}.

An important question that arises in extending this approach to moving platforms is whether measurement settings determined when the receiver is stationary remain effective as the optical geometry changes during motion. This is particularly relevant to the development of quantum receiver payloads, where reducing the number of optical components requiring continuous active control can simplify their implementation.

In this work, we investigate this question experimentally using a stationary source of polarization-entangled photon pairs and a self-contained moving ground receiver operating outdoors. The receiver, designed and fabricated at the Raman Research Institute, carries its own tracking optics, polarization analysers, single-photon detectors, time-tagging electronics and acquisition system and battery units. A lens-assisted, bidirectional beacon-based pointing system maintains optical alignment using motorised gimbal mirrors without requiring a separate fast-steering mirror. The polarization measurement settings are determined through two-photon quantum state tomography prior to motion and remain fixed throughout each pass.

Using the two-basis measurement configuration of the BBM92 protocol~\cite{BBM1992}, we characterise the performance of the link over eight receiver speed settings. We investigate the temporal stability of photon collection, the agreement between polarization measurements in the two bases and their evolution as the receiver traverses the free-space link. We further examine the performance of the moving receiver under additional channel attenuation. Together, these measurements allow us to assess the extent to which active spatial tracking and a polarization calibration performed at rest can support entanglement-based quantum communication with a moving receiver.

\section{Outdoor link}
\begin{figure}[H]
\centering
\includegraphics[width=.61\linewidth]{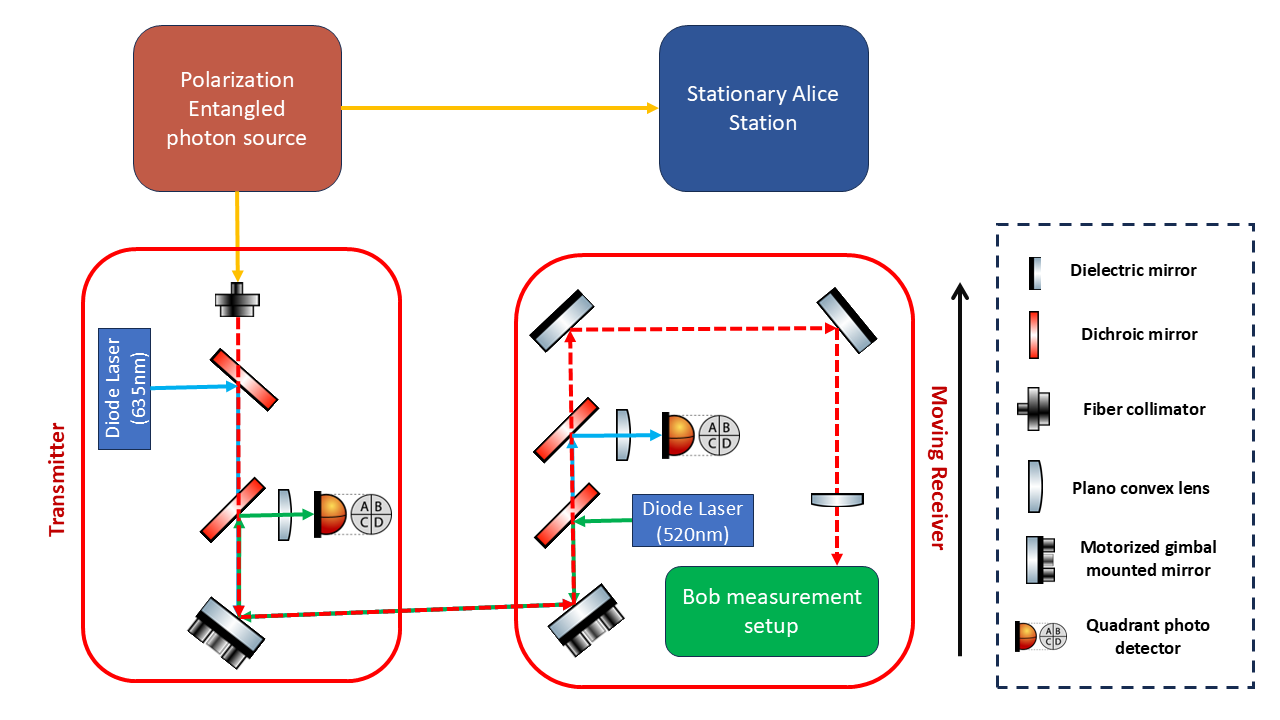}\hfill
\includegraphics[width=.37\linewidth]{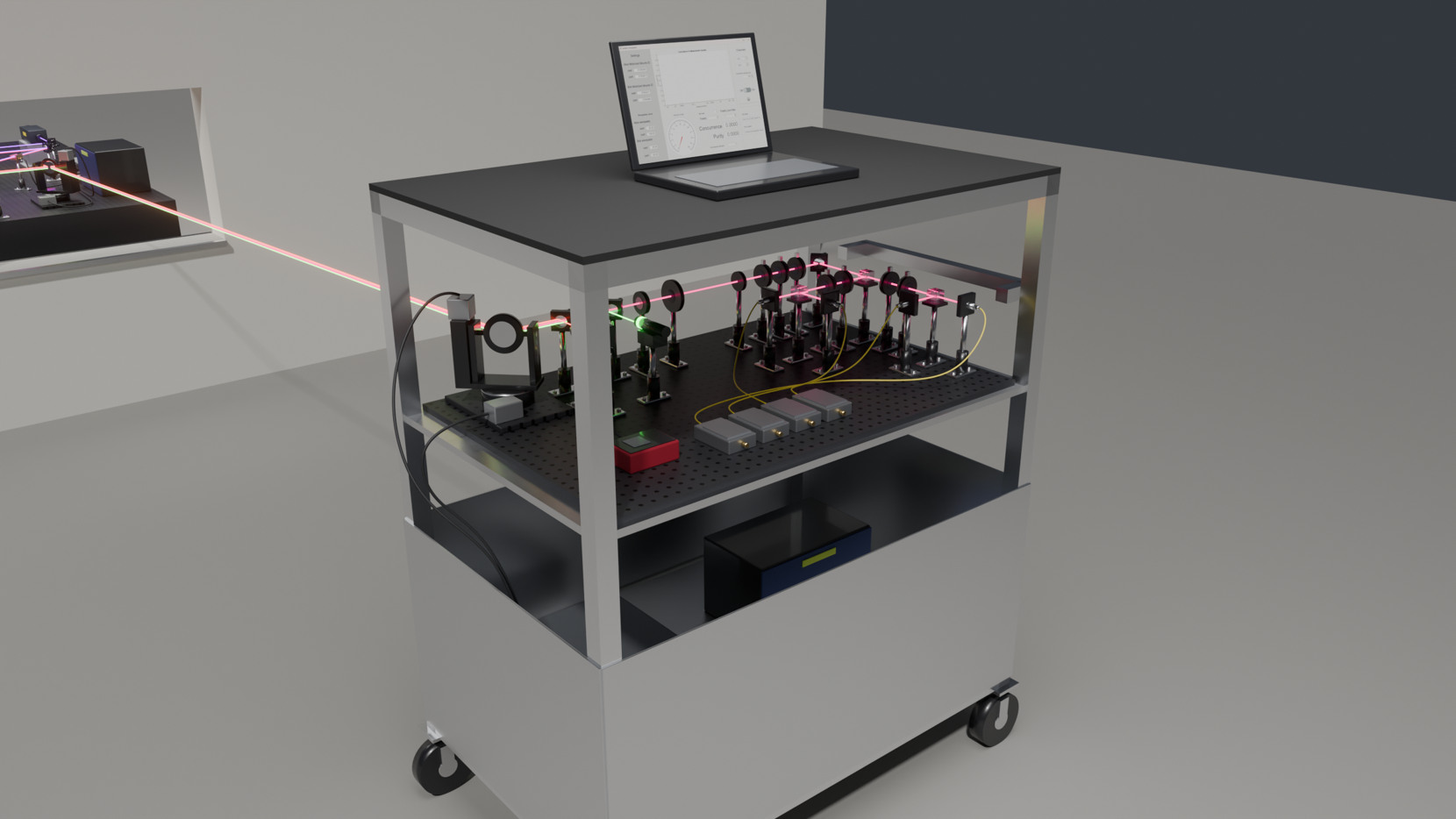}
\caption{Optical paths and receiver. Left, the quantum signal and forward beacon follow the transmitter and receiver gimbals. A second beacon propagates back to the transmitter. Dichroic mirrors separate the beacons from the quantum signal. Right, layout of Bob's analyser and detection system on the vehicle.}
\label{fig:apparatus}
\end{figure}

A 405~nm pump drove a type-II periodically poled KTP crystal in a Sagnac interferometer to generate pairs \cite{MUB:Chatterjee2023, Kim2006, Fedrizzi2007} near 810~nm. In the laboratory, the mean fidelity to the Bell state $\lvert\Psi^+\rangle$ was 0.952 (Appendix~\ref{app:optics}). %
Alice measured one photon of each entangled pair locally at the source station. Its partner travelled through an optical fibre to the stationary transmitter, from where it was launched into free space towards Bob on the moving vehicle (Fig.~\ref{fig:apparatus}).

The Raman Research Institute workshop designed and built the receiver as a self-contained vehicle carrying the tracking and analysis optics, single-photon detectors, timing electronics, computer and battery. We operated the link outdoors at night, with a nominal perpendicular separation of $1~m$ between the transmitter and the track.

\subsection{Pointing during motion}

Two motorised gimbal mirrors steered the beams without requiring a separate fast-steering mirror. The quadrant photodiode at the receiver monitored a 635 nm beacon to provide feedback to the transmitter gimbal. Similarly, the quadrant photodiode at the transmitter monitored a counter-propagating 520 nm beacon to provide feedback to the receiver gimbal (Fig.~\ref{fig:apparatus}). Each photodiode was equipped with a lens of 75 mm focal length to reduce spot motion. The feedback loops updated every 120–170 ms. At the receiver, a lens of 500 mm focal length facilitated coupling of the quantum signal into the multimode fibres during motion (Appendix \ref{app:optics}).
\subsection{Conventional and tomography-based analyser settings} \label{sub:MUB_comp}
Alice measured in the horizontal/vertical (H/V) and diagonal/antidiagonal (D/A) bases. At Bob, a non-polarizing beam splitter fed two arms, each with a quarter-wave and a half-wave plate. The conventional settings used Alice's nominal bases. For compensation, we reconstructed the two-photon density matrix at rest and projected its dominant eigenvector onto Alice's H and D states to choose Bob's two projections~\cite{MUB:Chatterjee2023}. Choosing them separately does not guarantee exact mutual unbiasedness. We held the waveplates fixed during motion.

Mean full-string QBER was about 20--21 percentage points lower with compensation in all three speed groups (Table~\ref{tab:bases}). The 18 compensated acquisitions were recorded indoors. The 18 conventional acquisitions were recorded on other dates at similar speeds. This comparison cannot isolate the effect of compensation alone.
\begin{table}[H]
\centering
\small
\caption{Comparison of conventional and tomography-based analyser settings
at similar vehicle speeds. Speeds are reported with their recorded standard
deviations. Sifted-key rates and full-string QBERs are presented as means
$\pm$ one sample standard deviation across six 20~s acquisitions per group.
All acquisitions were analysed using the same 1~ns coincidence window.}
\label{tab:bases}

\setlength{\tabcolsep}{4pt}
\begin{tabular*}{\linewidth}{@{\extracolsep{\fill}}cccccc@{}}
\toprule
\multicolumn{3}{c}{\textbf{Conventional settings}} &
\multicolumn{3}{c}{\textbf{Tomography-based settings}} \\
\cmidrule(r{0.7em}){1-3}
\cmidrule(l{0.7em}){4-6}

Speed & Sifted rate & Full-string QBER &
Speed & Sifted rate & Full-string QBER \\
(mm/s) & (kbit/s) & (\%) &
(mm/s) & (kbit/s) & (\%) \\

\midrule
$5.61 \pm 0.27$ & $38.60 \pm 1.11$ & $26.83 \pm 0.25$ &
$5.38 \pm 0.32$ & $38.32 \pm 2.86$ & $6.79 \pm 0.13$ \\

$9.28 \pm 0.30$ & $27.40 \pm 4.06$ & $26.56 \pm 0.30$ &
$9.29 \pm 0.25$ & $25.18 \pm 1.64$ & $6.42 \pm 0.14$ \\

$12.39 \pm 0.32$\rlap{$^{*}$} & $16.14 \pm 3.97$ & $26.66 \pm 0.94$ &
$12.02 \pm 0.34$ & $18.04 \pm 4.93$ & $5.60 \pm 0.35$ \\

\bottomrule
\end{tabular*}
\par\smallskip

\begin{minipage}{\linewidth}
\footnotesize
$^{*}$\,Includes run~5, in which Bob's count rate fell to the
dark-count level after about 11~s (Appendix~\ref{app:basistiming}).
\end{minipage}
\end{table}

\subsection{Selecting coincidences}\label{sec:timing}
We aligned pulse-per-second references and block boundaries, dividing each 20~s acquisition into five nominal 4~s blocks. We subtracted fixed detector delays calibrated separately for each session and estimated a single common centre $C_b$ per block to track clock drift. For corrected times $t_A'$ and $t_B'$, a candidate pair satisfied
\begin{equation}\label{eq:gate}
 \left|t_B'-t_A'-C_b\right|\leq 500~\mathrm{ps}.
\end{equation}
This 1~ns gate was common to all detector pairs. We matched clicks chronologically, using each at most once, and retained same-basis pairs without background subtraction (Appendix~\ref{app:processing}).

\subsection{Continuity and stability of photon collection}
An important consideration for a moving receiver is whether the measured average sifted-key rate is representative of sustained photon collection or arises from intermittent periods of high collection separated by substantial interruptions. To investigate this, we examined the sifted-key rates over progressively longer integration times, starting at 100~ms, shorter than a typical pointing correction cycle.

\begin{figure}[H]
\centering
\begin{minipage}[c]{.755\linewidth}
\includegraphics[width=1\linewidth,trim=6bp 6bp 9bp 7bp,clip]{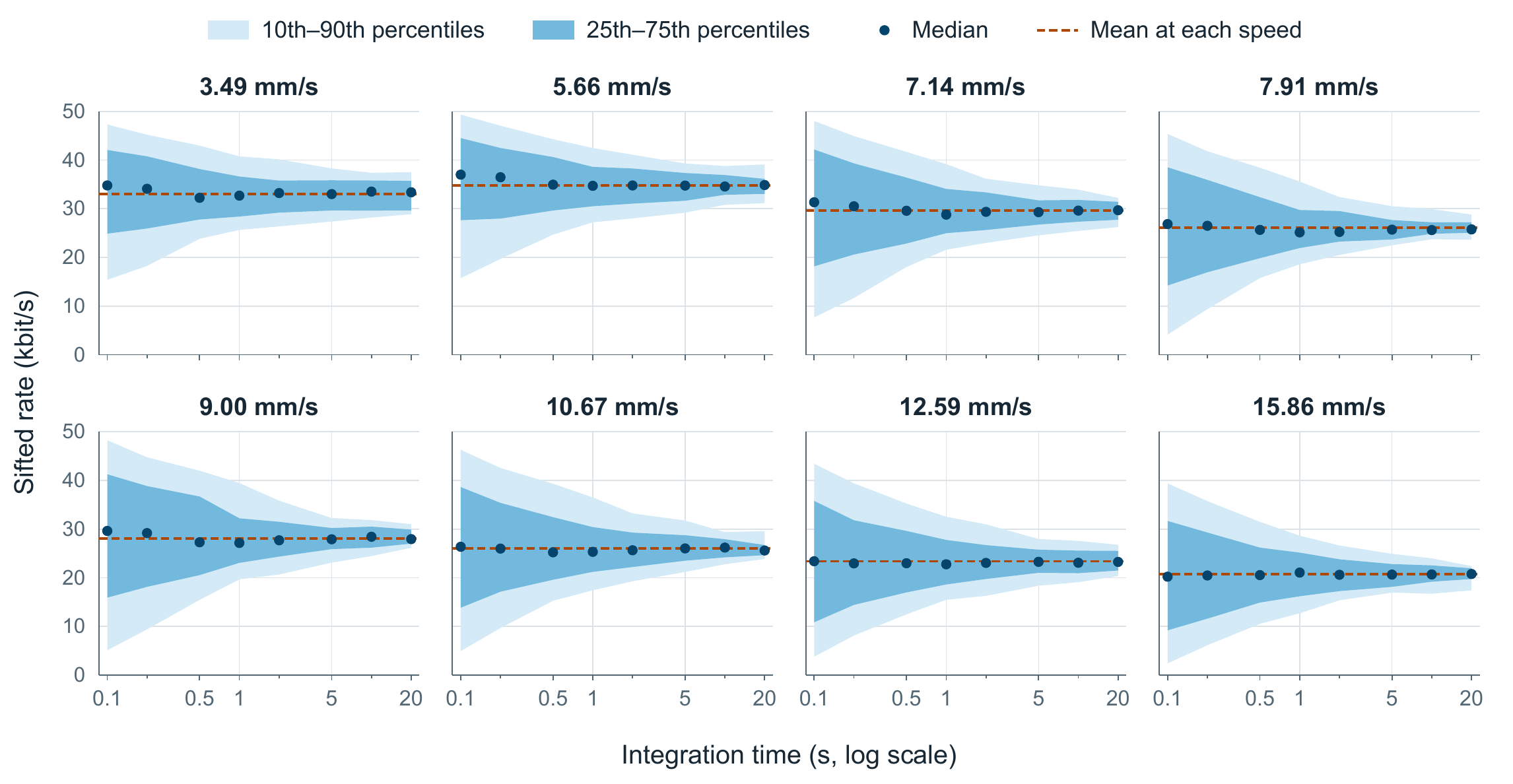}
\end{minipage}\hfill
\begin{minipage}[c]{.228\linewidth}
\captionsetup{font=footnotesize,justification=raggedright}
\caption{Distribution of sifted-key rates as a function of integration time at eight receiver speeds. The dark and light shaded regions contain the central 50\% and 80\% of the measured rates, respectively. Circles indicate the median and dashed lines indicate the mean rate at each speed. Each panel includes twenty 20~s acquisitions, divided into non-overlapping intervals of the indicated duration, including intervals with zero sifted bits.}\label{fig:continuity}
\end{minipage}
\end{figure}

Across all 160 acquisitions, 99.36\% of the 100~ms intervals contained sifted bits. We further examined the distribution of rates within these intervals (Fig.~\ref{fig:continuity}). At every speed, the median rate was within 6.6\% of the corresponding mean. Increasing the integration time from 100~ms to 1~s reduced the spread between the 10th and 90th percentiles by 53--59\%. The fraction of intervals delivering at least half the corresponding mean rate increased from 79.35\% to 98.53\%.
These observations indicate that, despite appreciable short-term fluctuations, the measured average rates are representative of typical collection rates during receiver motion.

\section{Measurements during motion}
\subsection{Sifted rates and errors by basis}
We averaged the encoder readings during each acquisition, then averaged the 20 results at each setting (Appendix~\ref{app:runlist}). The sifted rate is the number of retained same-basis pairs per second of live time. To characterise the link, we compared Alice's and Bob's complete sifted strings offline. This gives the observed error fraction for each acquisition without additional sampling fluctuations. For $n$ bits with $e$ disagreements, the full-string QBER, expressed as a percentage, is $100e/n$. In an operational key exchange, Alice and Bob would disclose a random sample to bound the error fraction in the remaining bits.
\\
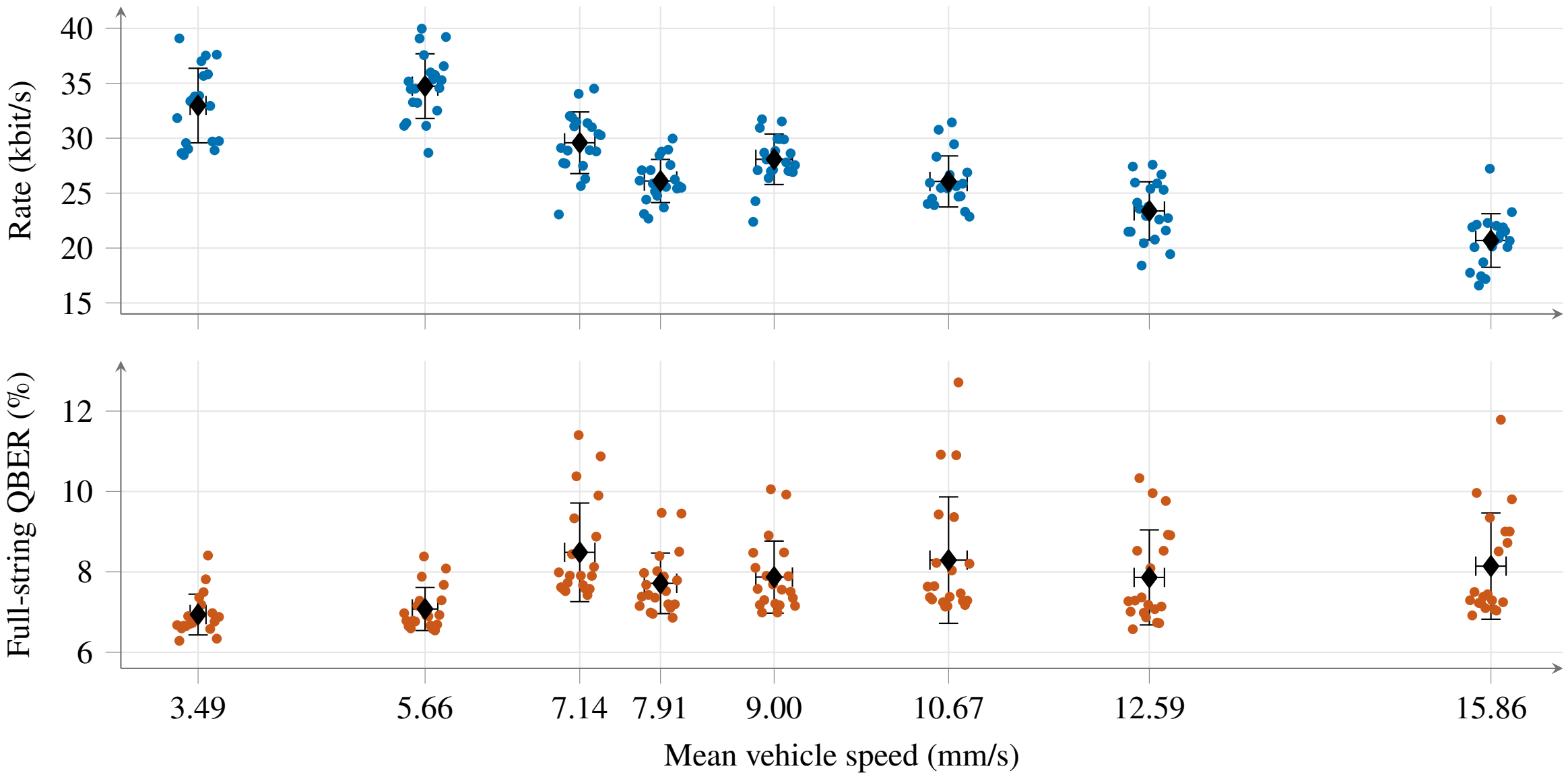
\begin{figure}[H]\centering
\begin{tikzpicture}
\begin{groupplot}[group style={group size=1 by 2,vertical sep=0.46cm},width=.96\linewidth,height=4.6cm,xmin=2.75,xmax=16.55,xtick={3.489,5.661,7.141,7.914,9.001,10.670,12.591,15.860},axis lines=left,grid=major,grid style={black!10},tick label style={font=\small},label style={font=\small},axis line style={black!55},tick align=outside]
\nextgroupplot[ylabel={Rate (kbit/s)},ymin=14,ymax=42,ytick={15,20,25,30,35,40},xticklabels={}]
\addplot[speedA,only marks,mark=*,mark size=1.18pt] coordinates {(3.289000,31.832400) (3.310053,39.080950) (3.331105,28.636350) (3.352158,28.470150) (3.373211,29.553500) (3.394263,29.017250) (3.415316,33.366550) (3.436368,33.532000) (3.457421,33.804500) (3.478474,33.379350) (3.499526,33.860400) (3.520579,37.010700) (3.541632,35.674450) (3.562684,37.519850) (3.583737,35.822500) (3.604789,32.938100) (3.625842,29.696500) (3.646895,28.900650) (3.667947,37.603650) (3.689000,29.734750) (5.461000,31.127800) (5.482053,31.389700) (5.503105,35.162550) (5.524158,34.474550) (5.545211,33.269500) (5.566263,34.513200) (5.587316,33.220950) (5.608368,39.075850) (5.629421,39.967950) (5.650474,37.565650) (5.671526,31.124300) (5.692579,28.670300) (5.713632,35.987950) (5.734684,35.338000) (5.755737,35.754200) (5.776789,32.509450) (5.797842,34.562450) (5.818895,35.285800) (5.839947,36.562900) (5.861000,39.214050) (6.941000,23.060300) (6.962053,29.109750) (6.983105,27.742000) (7.004158,27.681700) (7.025211,28.872000) (7.046263,32.020650) (7.067316,31.890800) (7.088368,31.081050) (7.109421,31.483400) (7.130474,34.037900) (7.151526,25.649900) (7.172579,27.484500) (7.193632,26.292700) (7.214684,31.377050) (7.235737,28.907850) (7.256789,31.005550) (7.277842,34.511950) (7.298895,28.795650) (7.319947,30.376950) (7.341000,30.268900) (7.714000,26.134350) (7.735053,27.086000) (7.756105,23.104250) (7.777158,24.410000) (7.798211,22.684600) (7.819263,27.092600) (7.840316,25.871900) (7.861368,25.151850) (7.882421,24.761650) (7.903474,28.445950) (7.924526,28.783900) (7.945579,23.688850) (7.966632,25.565950) (7.987684,28.954250) (8.008737,27.560450) (8.029789,29.966150) (8.050842,26.244000) (8.071895,25.420950) (8.092947,25.624100) (8.114000,25.494300) (8.801000,22.383800) (8.822053,24.266200) (8.843105,27.086250) (8.864158,30.942150) (8.885211,31.723600) (8.906263,28.678400) (8.927316,28.068300) (8.948368,26.363200) (8.969421,26.992400) (8.990474,27.115750) (9.011526,28.840200) (9.032579,29.944350) (9.053632,29.918850) (9.074684,31.524150) (9.095737,29.887950) (9.116789,27.795350) (9.137842,27.019150) (9.158895,28.617050) (9.179947,26.904800) (9.201000,27.544200) (10.470000,24.018350) (10.491053,25.937600) (10.512105,24.492750) (10.533158,23.904400) (10.554211,28.310950) (10.575263,30.769200) (10.596316,25.477450) (10.617368,25.548850) (10.638421,25.865900) (10.659474,25.443250) (10.680526,26.664550) (10.701579,31.435550) (10.722632,29.452050) (10.743684,25.636800) (10.764737,24.683600) (10.785789,24.723100) (10.806842,25.867200) (10.827895,23.306650) (10.848947,26.878400) (10.870000,22.856650) (12.391000,21.483900) (12.412053,21.482200) (12.433105,27.415700) (12.454158,25.959100) (12.475211,24.130600) (12.496263,23.572150) (12.517316,18.405350) (12.538368,20.444800) (12.559421,22.923600) (12.580474,23.761600) (12.601526,25.387600) (12.622579,27.586900) (12.643632,20.770000) (12.664684,25.883350) (12.685737,22.593550) (12.706789,26.691700) (12.727842,25.299850) (12.748895,21.595550) (12.769947,22.726450) (12.791000,19.443400) (15.660000,17.747750) (15.681053,21.899000) (15.702105,20.078350) (15.723158,22.130050) (15.744211,16.590200) (15.765263,17.439350) (15.786316,18.700600) (15.807368,17.177650) (15.828421,22.287000) (15.849474,27.221650) (15.870526,20.139300) (15.891579,20.619000) (15.912632,22.023350) (15.933684,20.875800) (15.954737,21.331100) (15.975789,21.879600) (15.996842,21.544050) (16.017895,20.089650) (16.038947,20.656450) (16.060000,23.272100)};
\addplot[black,only marks,mark=diamond*,mark size=2.7pt,semithick, 
error bars/.cd, x dir=both, x explicit, y dir=both, y explicit] 
coordinates {(3.489,32.971728)  +- (0.076,3.393389)
(5.661,34.738855)  +- (0.122,2.943871)
(7.141,29.582528)  +- (0.145,2.806587)
(7.914,26.102303)  +- (0.155,1.964205)
(9.001,28.080805)  +- (0.175,2.300964)
(10.670,26.063662) +- (0.178,2.325219)
(12.591,23.377868) +- (0.145,2.652103)
(15.860,20.685100) +- (0.145,2.440375)};
\nextgroupplot[ylabel={Full-string QBER (\%)},ymin=5.6,ymax=13.25,ytick={6,8,10,12},xlabel={Mean vehicle speed (mm/s)},xticklabels={3.49,5.66,7.14,7.91,9.00,10.67,12.59,15.86}]
\addplot[speedB,only marks,mark=*,mark size=1.18pt] coordinates {(3.289000,6.67653083) (3.310053,6.28567115) (3.331105,6.59668568) (3.352158,6.66083600) (3.373211,6.65149644) (3.394263,6.89831049) (3.415316,6.71121228) (3.436368,6.73207682) (3.457421,6.80693399) (3.478474,6.96104028) (3.499526,7.36346883) (3.520579,7.17927518) (3.541632,7.49640149) (3.562684,7.81546301) (3.583737,8.40798381) (3.604789,6.58052529) (3.625842,6.97472766) (3.646895,6.76351570) (3.667947,6.33927823) (3.689000,6.87966100) (5.461000,6.97206356) (5.482053,6.78869183) (5.503105,6.65011497) (5.524158,6.59559008) (5.545211,6.78699710) (5.566263,6.76770047) (5.587316,7.15933771) (5.608368,7.28173539) (5.629421,7.88131490) (5.650474,8.38345670) (5.671526,6.91726400) (5.692579,6.89546325) (5.713632,6.66375829) (5.734684,6.57875375) (5.755737,6.54356691) (5.776789,6.68943953) (5.797842,6.92832829) (5.818895,7.29316042) (5.839947,7.67718097) (5.861000,8.08358229) (6.941000,7.98818749) (6.962053,7.61823788) (6.983105,7.57317425) (7.004158,7.52229812) (7.025211,7.72980743) (7.046263,7.90708496) (7.067316,8.43864061) (7.088368,9.33221368) (7.109421,10.37784991) (7.130474,11.40258359) (7.151526,7.90548891) (7.172579,7.66977751) (7.193632,7.58005074) (7.214684,7.42373805) (7.235737,7.57527800) (7.256789,7.90019851) (7.277842,8.12486689) (7.298895,8.87755616) (7.319947,9.89928219) (7.341000,10.87353686) (7.714000,7.15112486) (7.735053,7.38444215) (7.756105,7.97320839) (7.777158,7.67922982) (7.798211,7.42904878) (7.819263,6.98880875) (7.840316,6.95658224) (7.861368,7.35929961) (7.882421,8.01864981) (7.903474,8.39398930) (7.924526,9.46831388) (7.945579,7.88514428) (7.966632,7.52367896) (7.987684,7.19600749) (8.008737,7.10674173) (8.029789,6.85957322) (8.050842,7.19383478) (8.071895,7.79003145) (8.092947,8.50215227) (8.114000,9.45054385) (8.801000,8.47554928) (8.822053,8.10180416) (8.843105,7.57579953) (8.864158,7.17791104) (8.885211,6.99022179) (8.906263,7.29904737) (8.927316,7.90161855) (8.948368,8.90502670) (8.969421,10.05523777) (8.990474,7.68722975) (9.011526,7.20764766) (9.032579,6.98896453) (9.053632,7.17022880) (9.074684,7.55801505) (9.095737,8.48301740) (9.116789,9.92324256) (9.137842,7.89236523) (9.158895,7.50688838) (9.179947,7.35203384) (9.201000,7.15450077) (10.470000,7.63395487) (10.491053,7.36845352) (10.512105,7.31440937) (10.533158,7.64587273) (10.554211,8.22331995) (10.575263,9.42874693) (10.596316,10.91592761) (10.617368,7.24631441) (10.638421,7.13642286) (10.659474,7.14806481) (10.680526,7.37927323) (10.701579,8.03723810) (10.722632,9.36335501) (10.743684,10.90229670) (10.764737,12.71269183) (10.785789,7.46488102) (10.806842,7.27311035) (10.827895,7.17627802) (10.848947,7.28689208) (10.870000,8.20308313) (12.391000,7.27079348) (12.412053,7.01068792) (12.433105,6.57488228) (12.454158,7.28723261) (12.475211,8.52527496) (12.496263,10.33168379) (12.517316,7.36497812) (12.538368,6.98221553) (12.559421,6.87021236) (12.580474,7.18154501) (12.601526,8.09076084) (12.622579,9.95889353) (12.643632,7.07390467) (12.664684,6.73637686) (12.685737,6.72404292) (12.706789,7.13817404) (12.727842,8.52495173) (12.748895,9.76451167) (12.769947,8.92396305) (12.791000,8.91099293) (15.660000,7.29472750) (15.681053,6.91721083) (15.702105,7.50061634) (15.723158,9.96382747) (15.744211,7.22806235) (15.765263,7.21844564) (15.786316,7.37997711) (15.807368,7.09788592) (15.828421,7.44469870) (15.849474,9.34660463) (15.870526,7.29270630) (15.891579,7.06411562) (15.912632,7.03753062) (15.933684,8.50985351) (15.954737,11.78467121) (15.975789,7.24647617) (15.996842,9.00294977) (16.017895,8.72289960) (16.038947,9.00396728) (16.060000,9.80508850)};
\addplot[black,only marks,mark=diamond*,mark size=2.7pt,semithick,
  error bars/.cd, x dir=both, x explicit, y dir=both, y explicit]
coordinates {
 (3.489,6.93905471)  +- (0.076,0.50709152)
 (5.661,7.07687502)  +- (0.122,0.53532242)
 (7.141,8.48599259)  +- (0.145,1.22646290)
 (7.914,7.71552028)  +- (0.155,0.75320207)
 (9.001,7.87031751)  +- (0.175,0.89657330)
 (10.670,8.29302933) +- (0.178,1.57221938)
 (12.591,7.86230391) +- (0.145,1.18125187)
 (15.860,8.14311575) +- (0.145,1.32071794)
};
\end{groupplot}
\end{tikzpicture}
\\
\caption{Sifted-key rate and full-string QBER for all 160 outdoor acquisitions. Dots represent individual 20 s acquisitions and are displaced horizontally for clarity. Diamonds indicate the mean values at each speed setting. Horizontal and vertical error bars represent one sample standard deviation in the measured vehicle speed and the corresponding sifted-key rate or QBER, respectively, across the 20 acquisitions.}\label{fig:speed}
\end{figure}
\begin{table}[H]\centering\small
\caption{Outdoor survey. Speed, sifted rate and mean full-string QBER are acquisition means $\pm$ one sample standard deviation ($n=20$). Counts cover 400~s per setting. Each pooled QBER is the total number of disagreements divided by the number of sifted bits in the indicated basis or in both bases together.}\label{tab:speed}
\setlength{\tabcolsep}{3.2pt}
\begin{tabular*}{\linewidth}{@{\extracolsep{\fill}}crrccrrr@{}}\toprule
 & & & & & \multicolumn{3}{c}{Pooled QBER (\%)}\\[-0.15em]
\cmidrule(l){6-8}
Speed (mm/s) & Sifted bits & Errors & Rate (kbit/s) & Mean QBER (\%) & H/V & D/A & Both\\\midrule
$3.489 \pm 0.076$ & 13,188,691 & 916,957 & $32.97\pm3.39$ & $6.94\pm0.51$ & 6.27 & 7.66 & 6.95\\
$5.661 \pm 0.122$ & 13,895,542 & 986,846 & $34.74\pm2.94$ & $7.08\pm0.54$ & 5.40 & 8.99 & 7.10\\
$7.141 \pm 0.145$ & 11,833,011 & 1,010,062 & $29.58\pm2.81$ & $8.49\pm1.23$ & 5.99 & 11.37 & 8.54\\
$7.914 \pm 0.155$ & 10,440,921 & 805,184 & $26.10\pm1.96$ & $7.72\pm0.75$ & 6.51 & 9.05 & 7.71\\
$9.001 \pm 0.175$ & 11,232,322 & 880,668 & $28.08\pm2.30$ & $7.87\pm0.90$ & 6.35 & 9.52 & 7.84\\
$10.670 \pm 0.178$ & 10,425,465 & 866,162 & $26.06\pm2.33$ & $8.29\pm1.57$ & 6.75 & 10.05 & 8.31\\
$12.591 \pm 0.145$ & 9,351,147 & 735,686 & $23.38\pm2.65$ & $7.86\pm1.18$ & 6.99 & 8.87 & 7.87\\
$15.860 \pm 0.145$ & 8,274,040 & 679,320 & $20.69\pm2.44$ & $8.14\pm1.32$ & 7.62 & 8.93 & 8.21\\
\bottomrule\end{tabular*}
\end{table}

Across all 160 acquisitions we recorded 88,641,139 sifted bits and 6,880,885 disagreements in 3,200~s of live time, giving an overall QBER of 7.76\%. The two slowest settings gave the highest mean rates. On a longer link, Bourgoin et al.~\cite{TruckQKD} reported 5,844 sifted bits in four selected seconds of a 10~s acquisition over approximately 650~m (1.46~kbit/s in those seconds).

At all eight settings, the pooled D/A error fraction exceeded the H/V fraction. The largest gap occurred at 7.14~mm/s, where H/V gave 5.99\% and D/A gave 11.37\%. The combined value, 8.54\%, weights each basis by its sifted count (Appendix~\ref{app:processing}).

Each of the six lower speeds was measured in a different calibration session. The two highest speeds each had a separate initial session and shared a later session for repeats (Table~\ref{tab:passes}). These data therefore cannot isolate the effect of speed from changes between sessions. At the start of each session, we performed two-photon quantum state tomography with the receiver at rest and set Bob's analyser waveplates to the compensated projections described in Sec. \ref{sub:MUB_comp}. These settings were then held fixed for every acquisition in that session.

\clearpage
\subsection{Changes within a pass}
Figure~\ref{fig:angle} shows four excerpts from the survey. The vehicle started about 2~s before each acquisition and stopped about 1~s afterwards. We converted the recorded positions to angles using the midpoint of each segment as the origin and a nominal 1~m track separation. Equal plotted angles need not correspond to the same position on different passes.
\begingroup
\setlength{\intextsep}{6pt}
\input{figures-and-tables/figure-04-angular-traverses.tex}
\endgroup
In all four excerpts the last acquisition had a higher QBER than the first, although the increase was not monotonic. At 5.66~mm/s the QBER rose from 6.92\% to 8.08\%. In the fastest group it rose from 7.29\% to 9.96\%, while the sifted rate increased from 17.75 to 22.13~kbit/s.

Of 25 passes, 24 had at least two measurements (Table~\ref{tab:passes}). QBER increased from first to last in 21, with a median change of $+1.57$ percentage points across all 24. Passes varied in length and several shared a calibration.

\section{Discussion}
The sifted rate and QBER both rose from the first to the last acquisition in 18 of 24 passes. The measurements cannot separate the effects of position, coupling and polarization transmission. We lack a verified stationary reference for each session, so we cannot quantify the effect of motion alone.

We estimated accidentals separately for the speed survey. In each block we counted same-basis pairs with corrected delays 15--35~ns before the common centre. Assuming a locally flat background, we divided this count by 20 to estimate the background in the 1~ns gate. Summing within each speed group and dividing by the corresponding in-gate candidate count gave 7.92--8.46\%. These estimates apply to same-basis candidates before one-to-one matching. All measured QBERs include accidentals.

The estimated angular speeds overlap those in a low-Earth-orbit pass (Appendix~\ref{app:orbit}). Adding filters on the short link (Appendix~\ref{app:loss}) does not reproduce an orbit's atmospheric path, changing range or angular acceleration.

We report sifted rates only. Both finite-key and asymptotic secret-key rates require bounds on basis overlap and detector-dependent acceptance that we have yet to establish ~\cite{finite_keyrate,Fung2009}. Aligned peaks can still differ in shape. Laboratory source tomography alone cannot certify entanglement during motion.

\enlargethispage{2\baselineskip}
\medskip
\noindent\textbf{Acknowledgements.} We thank Melvee George for assistance with the initial characterisations. The National Quantum Mission (NQM) of the Department of Science and Technology, Government of India, provided partial support for this work.

\smallskip
\noindent\textbf{Data availability.} Data are available from the corresponding author upon reasonable request.
\bigskip
\\

\appendix

\noindent{\Large\bfseries Appendix}

\section{Source and pointing measurements}\label{app:optics}
The periodically poled KTP crystal had a poling period of $10\,\mu$m. It operated at $46.3\,^{\circ}\mathrm{C}$ with a pump power of $37\pm2$~mW. At the source characterization setting the logbook records instantaneous singles rates of approximately 5~MHz at Alice and 4.2~MHz at Bob, and approximately $2.2\times10^5$ coincidences/s. These readings characterize the source operating point. Transmission through the moving link, timing selection and basis sifting all enter the rates in Table~\ref{tab:speed}.
\begin{figure}[H]
\centering
\begin{minipage}{.45\linewidth}\includegraphics[width=\linewidth]{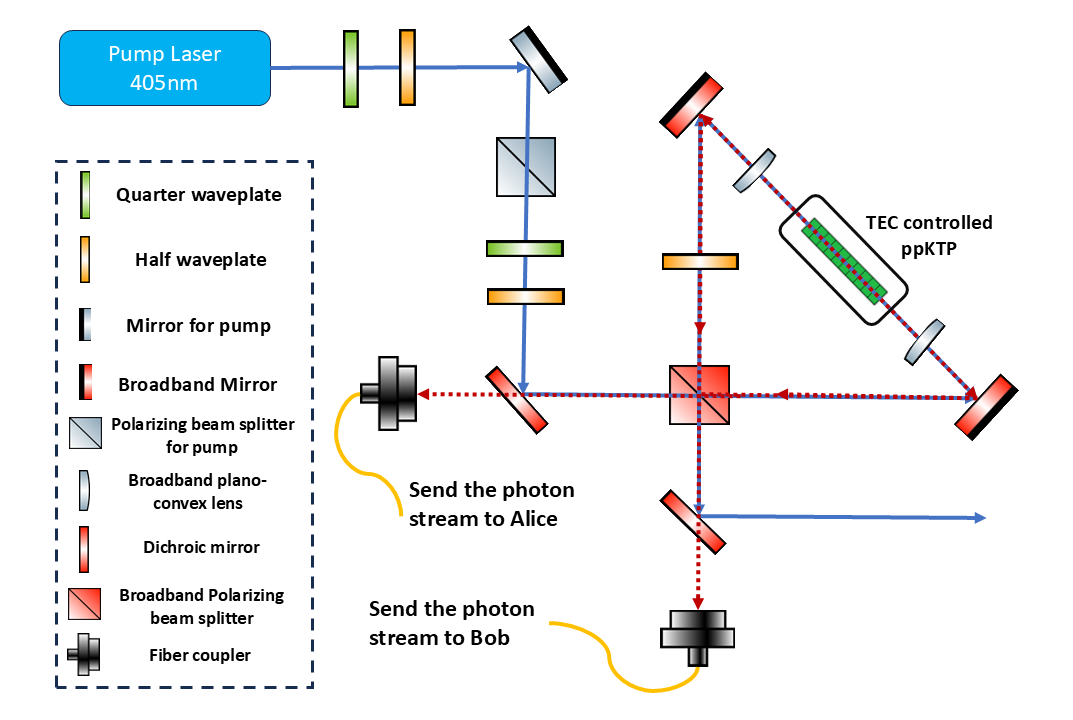}\end{minipage}\hfill
\begin{minipage}{.54\linewidth}\centering
\includegraphics[width=.59\linewidth]{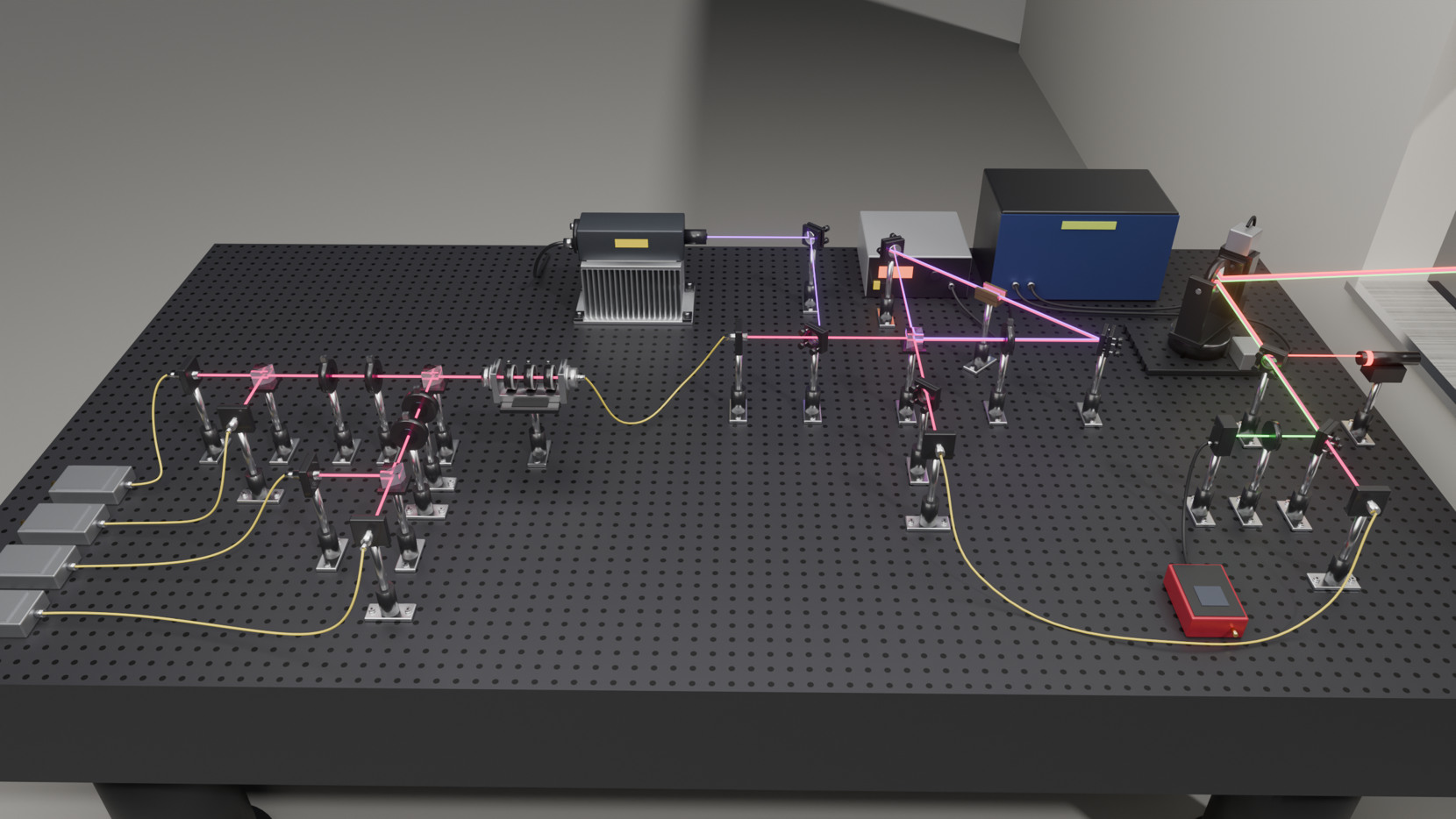}\par\smallskip
\includegraphics[width=.59\linewidth]{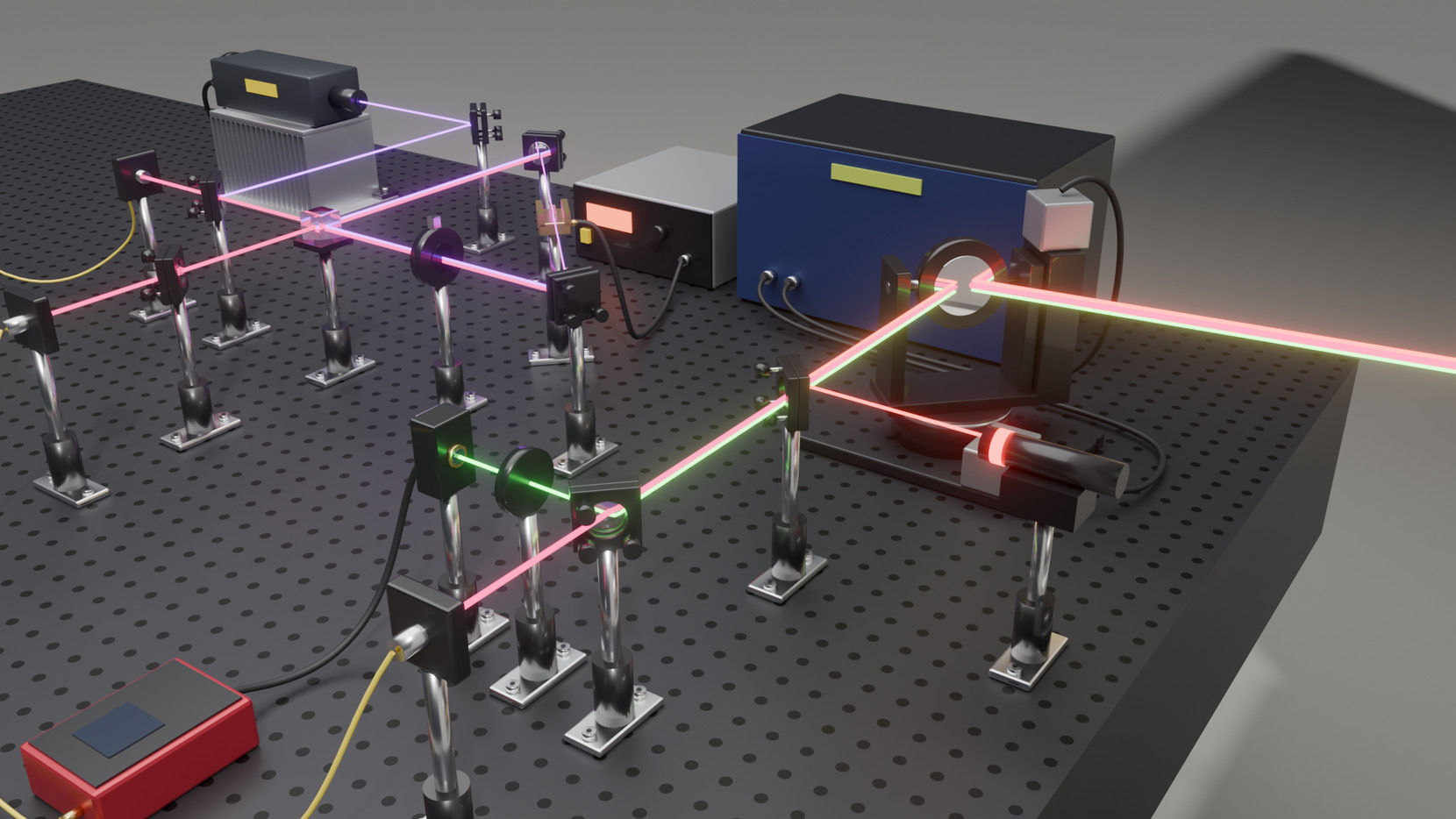}
\end{minipage}
\caption{Entangled-photon source (left), transmitter station (upper right) and transmit gimbal assembly (lower right). The receiver travels with its analysers, detectors, timing electronics and acquisition computer.}
\label{fig:source}
\end{figure}

We characterized the source in the laboratory on 7 October 2026. Each of eight reconstructions used 36 joint projections formed by combining H, V, D, A, right circular and left circular polarizations at the two stations~\cite{James2001}. We fitted a positive semidefinite density matrix to the counts, including the expected accidental coincidences estimated from the singles rates and a 1.024~ns window. In the source measurement convention, $\lvert\Psi^+\rangle=(\lvert HV\rangle+\lvert VH\rangle)/\sqrt{2}$. The fidelity $\langle\Psi^+\rvert\rho\lvert\Psi^+\rangle$ was $0.952\pm0.004$, the concurrence $0.920\pm0.005$ and the purity $\mathrm{Tr}(\rho^2)$ $0.922\pm0.004$. The spreads are sample standard deviations across the eight reconstructions. We retained accidental coincidences in the moving-link analysis.

\begin{figure}[H]\centering
\begin{minipage}{.65\linewidth}\centering
\makebox[.50\linewidth][c]{\small Without added lenses}%
\makebox[.50\linewidth][c]{\small With added lenses}\par\smallskip
\includegraphics[width=\linewidth]{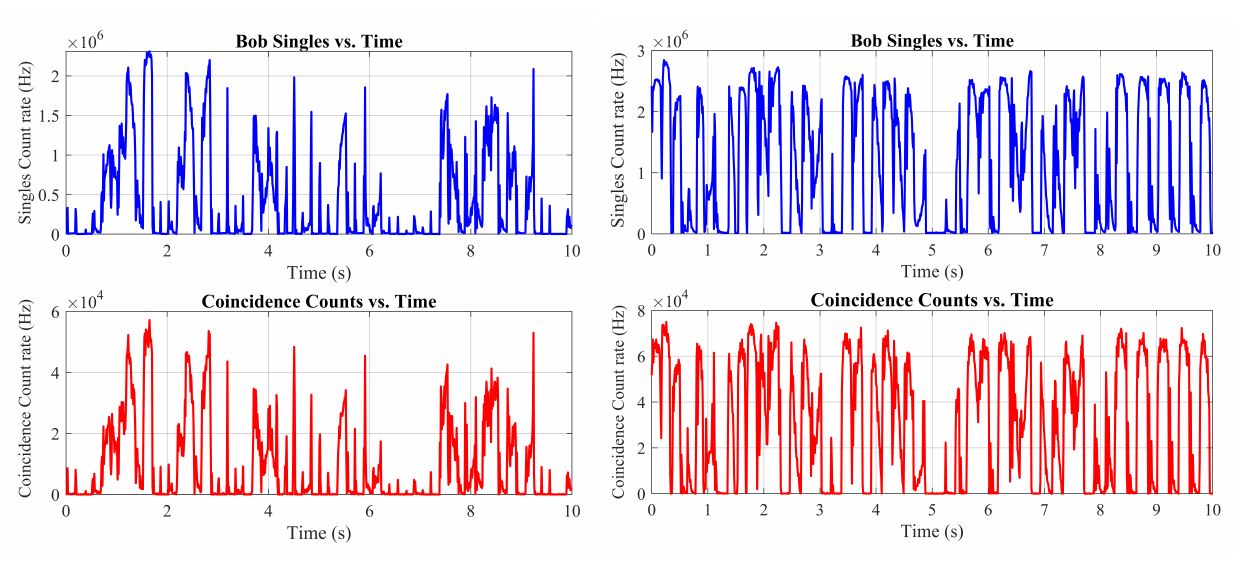}\par
\includegraphics[width=.98\linewidth]{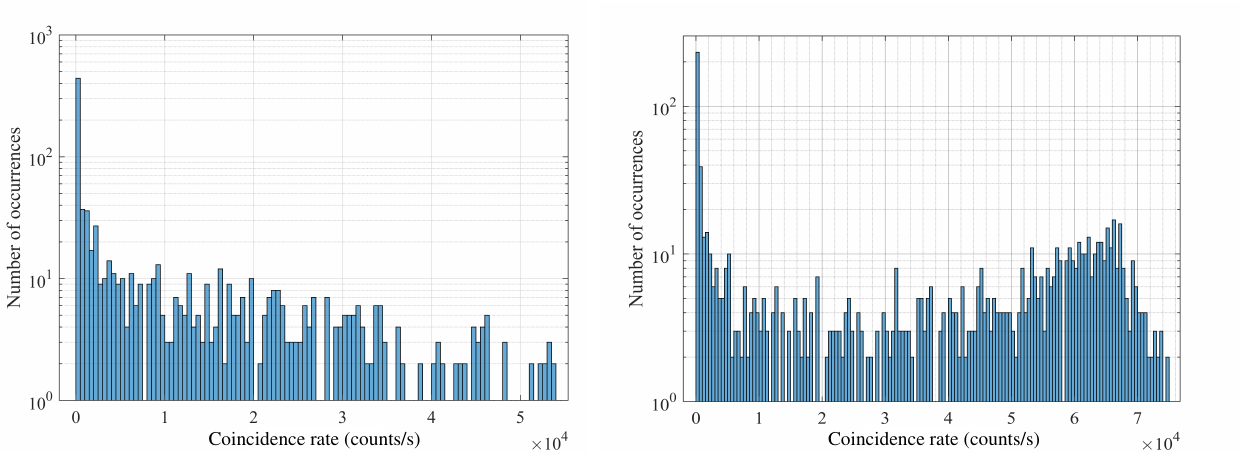}
\end{minipage}
\caption{Collection in two 10~s alignment tests at different speeds. The top two rows show Bob's singles and the coincidence rate. Each histogram counts the same 1,000 consecutive 10~ms coincidence-rate samples as the trace above it, on a logarithmic count axis.}\label{fig:lens}
\end{figure}

We centred the beacons on the quadrant photodiodes and maximized coupling into Bob's $100\,\mu$m-core multimode fibres. Figure~\ref{fig:lens} illustrates two alignment tests at different speeds. The traces show interruptions in collection, but the speed difference prevents a quantitative estimate of the gain from the lenses.

\section{Angular speeds on the track and in orbit}\label{app:orbit}
For a straight track at perpendicular distance $D$, an along-track displacement $x$ from closest approach gives $\theta=\arctan(x/D)$. Differentiating gives the angular rate
\begin{equation}
 |\dot\theta|=\frac{|\dot x|}{D}\cos^2\theta .
\end{equation}
At closest approach, $\theta=0$. For a nominal $D=1$~m, the measured group means of 3.49--15.86~mm/s correspond to estimated angular speeds of about 3.5--15.9~mrad/s. The angular speed decreases away from closest approach even at constant vehicle speed. The chosen origins in Fig.~\ref{fig:angle} do not establish where closest approach occurred.

\begin{figure}[H]
\centering\scalebox{.90}{\begin{tikzpicture}
\begin{axis}[width=.84\linewidth,height=5.3cm,xmin=-80,xmax=80,ymin=0,ymax=16,xlabel={Signed zenith angle (degrees)},ylabel={Angular speed (mrad/s)},xtick={-80,-60,-40,-20,0,20,40,60,80},ytick={0,4,8,12,16},axis lines=left,grid=major,grid style={black!10},legend style={draw=none,font=\footnotesize,at={(.5,1.04)},anchor=south},legend columns=4]
\addplot[thick,speedA,solid] coordinates {(-80,1.83221) (-78,2.04408) (-76,2.28022) (-74,2.54073) (-72,2.82535) (-70,3.13354) (-68,3.46447) (-66,3.81708) (-64,4.19010) (-62,4.58206) (-60,4.99135) (-58,5.41621) (-56,5.85476) (-54,6.30502) (-52,6.76493) (-50,7.23235) (-48,7.70511) (-46,8.18096) (-44,8.65766) (-42,9.13293) (-40,9.60451) (-38,10.07014) (-36,10.52757) (-34,10.97462) (-32,11.40912) (-30,11.82898) (-28,12.23218) (-26,12.61675) (-24,12.98086) (-22,13.32272) (-20,13.64070) (-18,13.93324) (-16,14.19892) (-14,14.43647) (-12,14.64473) (-10,14.82269) (-8,14.96949) (-6,15.08441) (-4,15.16689) (-2,15.21654) (0,15.23312) (2,15.21654) (4,15.16689) (6,15.08441) (8,14.96949) (10,14.82269) (12,14.64473) (14,14.43647) (16,14.19892) (18,13.93324) (20,13.64070) (22,13.32272) (24,12.98086) (26,12.61675) (28,12.23218) (30,11.82898) (32,11.40912) (34,10.97462) (36,10.52757) (38,10.07014) (40,9.60451) (42,9.13293) (44,8.65766) (46,8.18096) (48,7.70511) (50,7.23235) (52,6.76493) (54,6.30502) (56,5.85476) (58,5.41621) (60,4.99135) (62,4.58206) (64,4.19010) (66,3.81708) (68,3.46447) (70,3.13354) (72,2.82535) (74,2.54073) (76,2.28022) (78,2.04408) (80,1.83221)};
\addlegendentry{500 km}
\addplot[thick,speedB,dashed] coordinates {(-80,1.70601) (-78,1.88323) (-76,2.07954) (-74,2.29502) (-72,2.52950) (-70,2.78258) (-68,3.05363) (-66,3.34184) (-64,3.64623) (-62,3.96566) (-60,4.29884) (-58,4.64441) (-56,5.00085) (-54,5.36660) (-52,5.74001) (-50,6.11937) (-48,6.50293) (-46,6.88889) (-44,7.27546) (-42,7.66079) (-40,8.04306) (-38,8.42045) (-36,8.79115) (-34,9.15340) (-32,9.50545) (-30,9.84562) (-28,10.17226) (-26,10.48380) (-24,10.77873) (-22,11.05564) (-20,11.31319) (-18,11.55013) (-16,11.76532) (-14,11.95771) (-12,12.12638) (-10,12.27050) (-8,12.38939) (-6,12.48245) (-4,12.54925) (-2,12.58946) (0,12.60289) (2,12.58946) (4,12.54925) (6,12.48245) (8,12.38939) (10,12.27050) (12,12.12638) (14,11.95771) (16,11.76532) (18,11.55013) (20,11.31319) (22,11.05564) (24,10.77873) (26,10.48380) (28,10.17226) (30,9.84562) (32,9.50545) (34,9.15340) (36,8.79115) (38,8.42045) (40,8.04306) (42,7.66079) (44,7.27546) (46,6.88889) (48,6.50293) (50,6.11937) (52,5.74001) (54,5.36660) (56,5.00085) (58,4.64441) (60,4.29884) (62,3.96566) (64,3.64623) (66,3.34184) (68,3.05363) (70,2.78258) (72,2.52950) (74,2.29502) (76,2.07954) (78,1.88323) (80,1.70601)};
\addlegendentry{600 km}
\addplot[thick,speedC,dashdotted] coordinates {(-80,1.60702) (-78,1.75925) (-76,1.92696) (-74,2.11025) (-72,2.30897) (-70,2.52282) (-68,2.75130) (-66,2.99378) (-64,3.24945) (-62,3.51740) (-60,3.79659) (-58,4.08590) (-56,4.38410) (-54,4.68991) (-52,5.00196) (-50,5.31885) (-48,5.63913) (-46,5.96133) (-44,6.28395) (-42,6.60547) (-40,6.92438) (-38,7.23917) (-36,7.54834) (-34,7.85042) (-32,8.14397) (-30,8.42758) (-28,8.69990) (-26,8.95961) (-24,9.20547) (-22,9.43629) (-20,9.65096) (-18,9.84844) (-16,10.02779) (-14,10.18814) (-12,10.32870) (-10,10.44882) (-8,10.54789) (-6,10.62545) (-4,10.68112) (-2,10.71463) (0,10.72582) (2,10.71463) (4,10.68112) (6,10.62545) (8,10.54789) (10,10.44882) (12,10.32870) (14,10.18814) (16,10.02779) (18,9.84844) (20,9.65096) (22,9.43629) (24,9.20547) (26,8.95961) (28,8.69990) (30,8.42758) (32,8.14397) (34,7.85042) (36,7.54834) (38,7.23917) (40,6.92438) (42,6.60547) (44,6.28395) (46,5.96133) (48,5.63913) (50,5.31885) (52,5.00196) (54,4.68991) (56,4.38410) (58,4.08590) (60,3.79659) (62,3.51740) (64,3.24945) (66,2.99378) (68,2.75130) (70,2.52282) (72,2.30897) (74,2.11025) (76,1.92696) (78,1.75925) (80,1.60702)};
\addlegendentry{700 km}
\addplot[thick,speedD,densely dotted] coordinates {(-80,1.52580) (-78,1.65908) (-76,1.80524) (-74,1.96434) (-72,2.13628) (-70,2.32080) (-68,2.51750) (-66,2.72586) (-64,2.94522) (-62,3.17481) (-60,3.41379) (-58,3.66121) (-56,3.91605) (-54,4.17722) (-52,4.44359) (-50,4.71398) (-48,4.98716) (-46,5.26190) (-44,5.53691) (-42,5.81092) (-40,6.08266) (-38,6.35084) (-36,6.61420) (-34,6.87149) (-32,7.12148) (-30,7.36299) (-28,7.59486) (-26,7.81598) (-24,8.02529) (-22,8.22179) (-20,8.40453) (-18,8.57264) (-16,8.72530) (-14,8.86178) (-12,8.98143) (-10,9.08366) (-8,9.16799) (-6,9.23400) (-4,9.28138) (-2,9.30990) (0,9.31942) (2,9.30990) (4,9.28138) (6,9.23400) (8,9.16799) (10,9.08366) (12,8.98143) (14,8.86178) (16,8.72530) (18,8.57264) (20,8.40453) (22,8.22179) (24,8.02529) (26,7.81598) (28,7.59486) (30,7.36299) (32,7.12148) (34,6.87149) (36,6.61420) (38,6.35084) (40,6.08266) (42,5.81092) (44,5.53691) (46,5.26190) (48,4.98716) (50,4.71398) (52,4.44359) (54,4.17722) (56,3.91605) (58,3.66121) (60,3.41379) (62,3.17481) (64,2.94522) (66,2.72586) (68,2.51750) (70,2.32080) (72,2.13628) (74,1.96434) (76,1.80524) (78,1.65908) (80,1.52580)};
\addlegendentry{800 km}
\end{axis}
\end{tikzpicture}}
\caption{Calculated line-of-sight angular speed for circular overhead passes at four orbital altitudes. The two halves of each curve describe approach and recession at equal absolute zenith angles.}
\label{fig:orbit}
\end{figure}
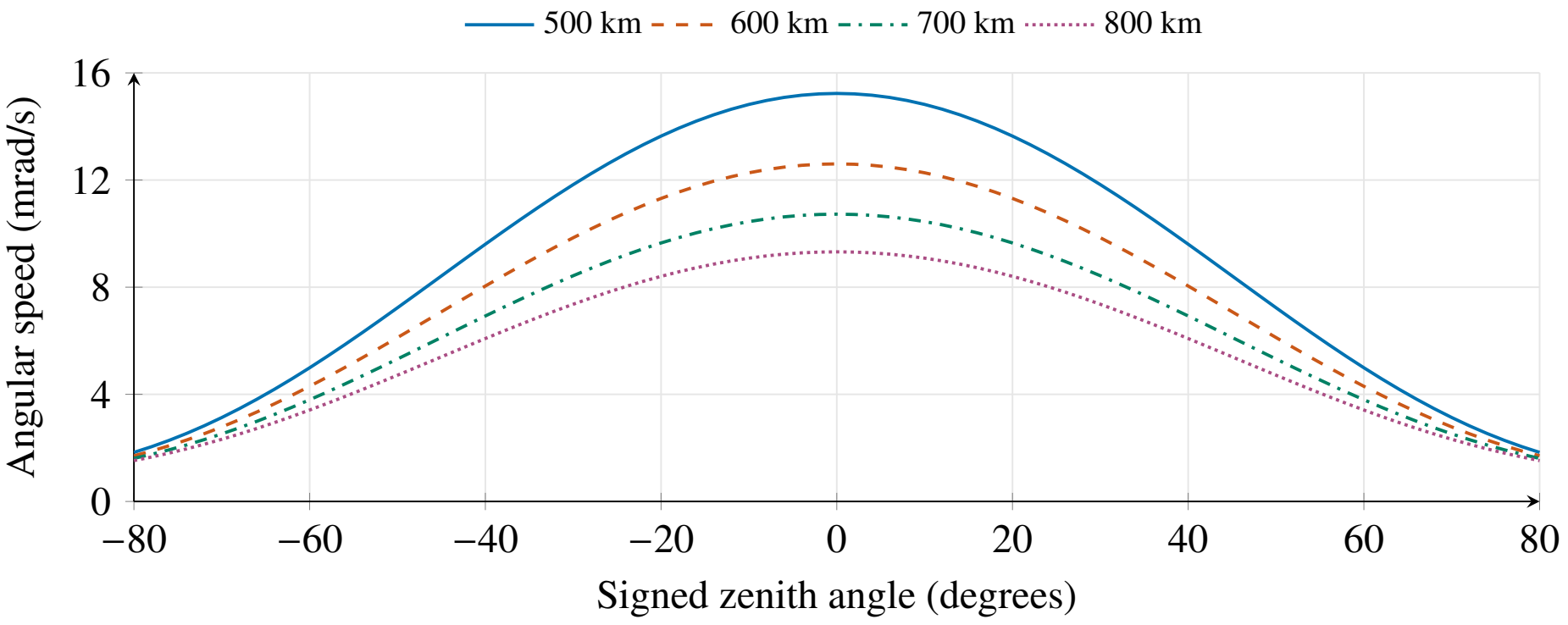

For a circular orbit of radius $r=R+h$ passing directly over a stationary observer on a spherical Earth of radius $R$, let $z$ be the signed angle from zenith. Write $a=\sqrt{r^2-R^2\sin^2 z}$. The slant range is $d=a-R\cos z$. Projecting the orbital velocity $v=\sqrt{GM/r}$ perpendicular to the line of sight gives
\begin{equation}
 |\dot z|=\frac{v}{r}\frac{a}{d}.
\end{equation}
We neglect Earth's rotation. With $R=6371$~km and $GM=398600.44~\mathrm{km^3\,s^{-2}}$, the zenith rate $v/h$ decreases from 15.23~mrad/s at 500~km to 9.32~mrad/s at 800~km (Fig.~\ref{fig:orbit}). The track reproduces part of this range of pointing rates. The path length, atmospheric propagation and angular acceleration differ.

\section{Attenuation on the short link}\label{app:loss}
We inserted neutral-density filters in the short free-space link. The nominal attenuation in decibels is ten times the optical density. We retained all 41 of the 66 acquisitions with a matching record of vehicle motion, giving 820~s of live time (Appendix~\ref{app:runlist}). The mean speed across these 20~s acquisitions was $12.56\pm0.43$~mm/s, where the spread is the sample standard deviation of the acquisition means. We applied the session delays and the 1~ns gate of Eq.~\eqref{eq:gate}. The sifted rates and full-string QBERs include all accepted background coincidences.
\begin{table}[H]\centering\small
\caption{Attenuation measurements during motion. Entries give means and sample standard deviations. Five acquisitions at 13~dB and six at each other setting had matching motor records. We calculated QBER over each complete sifted string. Appendix~\ref{app:runlist} lists all 41 acquisitions.}\label{tab:loss}
\begin{tabular}{@{}rccc@{}}\toprule
Filter loss (dB) & Sifted rate (bit/s) & QBER (\%) & Net signal-to-background ratio\\\midrule
5 & $8300.0\pm472.5$ & $7.98\pm0.34$ & $12.24\pm0.11$\\
13 & $1901.2\pm166.8$ & $7.74\pm0.27$ & $12.43\pm0.13$\\
20 & $519.7\pm46.6$ & $9.43\pm0.30$ & $12.10\pm0.38$\\
23 & $129.1\pm6.5$ & $9.49\pm0.46$ & $9.71\pm0.43$\\
26 & $83.8\pm6.6$ & $8.13\pm0.72$ & $10.39\pm0.38$\\
30 & $35.1\pm4.9$ & $9.31\pm1.38$ & $8.12\pm0.58$\\
35 & $19.5\pm0.8$ & $12.86\pm1.02$ & $6.13\pm0.18$\\
\bottomrule\end{tabular}
\end{table}

\subsection{Signal relative to accidental coincidences}
For each block $b$ we counted all candidate pairs $P_b$ within the gate across all 16 detector combinations, before unique matching and basis sifting. In the 30--110~ns delay histogram, we used only complete 100~ps bins whose upper edge lay at or below $C_b-10$~ns or whose lower edge lay at or above $C_b+10$~ns. If $\bar h_b$ is the mean count in these bins, the expected background in a 1~ns gate is $B_b=10\bar h_b$. We combined the five blocks to obtain the net signal-to-background ratio
\begin{equation}
 \mathrm{SBR}=\frac{\sum_b P_b-\sum_b B_b}{\sum_b B_b}.
\end{equation}
We calculated this ratio for each acquisition and then averaged the ratios at each filter setting. We retained all accepted events when forming the sifted strings.
\begin{figure}[H]\centering
\begin{tikzpicture}
\begin{groupplot}[group style={group size=3 by 1,horizontal sep=1.36cm},scale only axis,width=.244\linewidth,height=4.05cm,xmin=3,xmax=37,xtick={5,13,20,23,26,30,35},axis lines=left,grid=major,grid style={black!10},tick label style={font=\small},label style={font=\small},axis line style={black!55},tick align=outside,xticklabel style={font=\scriptsize}]
\nextgroupplot[ymode=log,log basis y=10,ymin=10,ymax=15000,ytick={10,100,1000,10000},yticklabels={10,100,$10^3$,$10^4$},title={\small Sifted rate (bit/s)}]
\addplot[speedA,only marks,mark=*,mark size=1.85pt,semithick,error bars/.cd,y dir=both,y explicit] coordinates {(5.000000,8299.98333333) +- (0,472.53290220) (13.000000,1901.15000000) +- (0,166.84673731) (20.000000,519.73333333) +- (0,46.57766275) (23.000000,129.06666667) +- (0,6.45528208) (26.000000,83.76666667) +- (0,6.62039778) (30.000000,35.10833333) +- (0,4.86255248) (35.000000,19.54166667) +- (0,0.78703029)};
\nextgroupplot[ymin=6,ymax=15,ytick={6,8,10,12,14},title={\small Full-string QBER (\%)}]
\addplot[speedB,only marks,mark=*,mark size=1.85pt,semithick,error bars/.cd,y dir=both,y explicit] coordinates {(5.000000,7.97879500) +- (0,0.33561019) (13.000000,7.74066622) +- (0,0.26579400) (20.000000,9.42655180) +- (0,0.30021502) (23.000000,9.49291528) +- (0,0.45775165) (26.000000,8.12549894) +- (0,0.71589828) (30.000000,9.31389756) +- (0,1.37724891) (35.000000,12.85641552) +- (0,1.02275163)};
\nextgroupplot[ymin=5,ymax=13.5,ytick={6,8,10,12},title={\small Net signal-to-background ratio}]
\addplot[speedC,only marks,mark=*,mark size=1.85pt,semithick,error bars/.cd,y dir=both,y explicit] coordinates {(5.000000,12.23798211) +- (0,0.10620316) (13.000000,12.43334962) +- (0,0.13105684) (20.000000,12.10377202) +- (0,0.38063431) (23.000000,9.70537449) +- (0,0.42583274) (26.000000,10.39469978) +- (0,0.38180344) (30.000000,8.11745981) +- (0,0.57840796) (35.000000,6.12600386) +- (0,0.18243747)};
\end{groupplot}
\end{tikzpicture}\par{\small Nominal filter loss (dB)}
\caption{Attenuation on the short link. The rate axis is logarithmic. Points and bars show the mean and sample standard deviation across five acquisitions at 13~dB and six at every other setting (Table~\ref{tab:loss}). The signal-to-background ratio uses all detector combinations before sifting.}\label{fig:loss}
\end{figure}
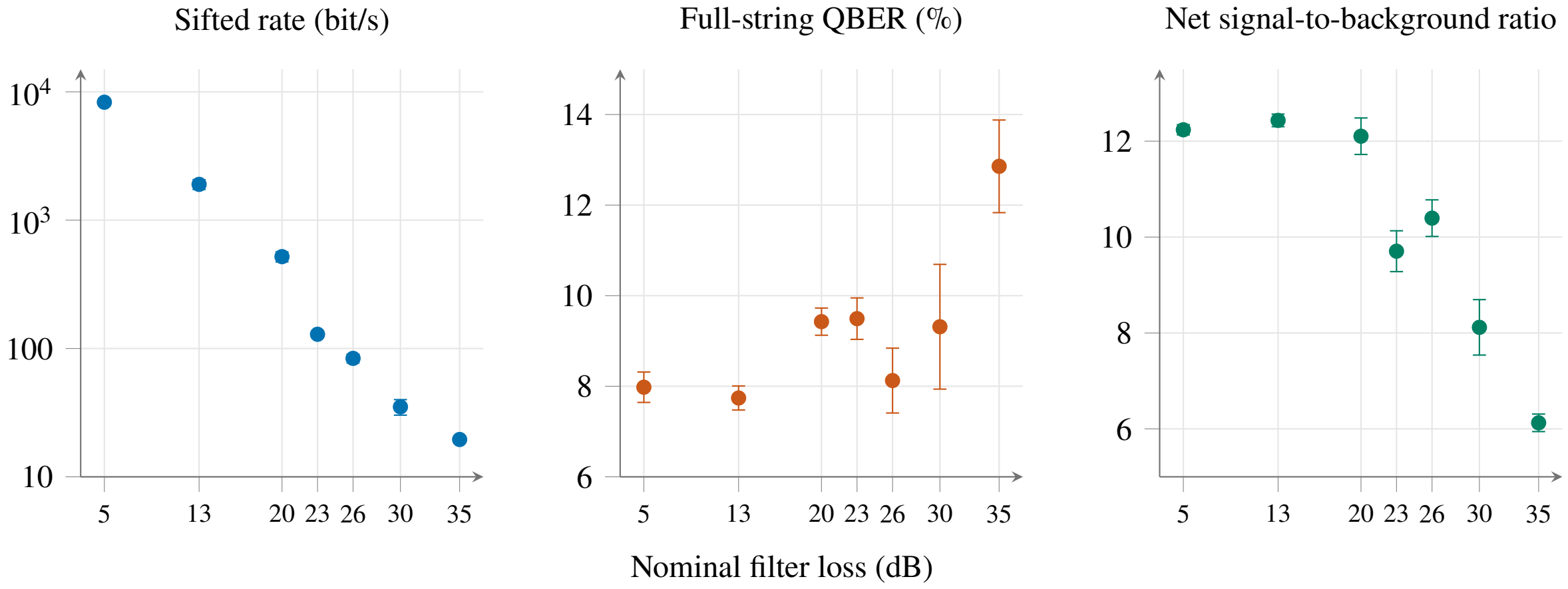
From 5 to 35~dB the mean sifted rate fell by a factor of about 425, the mean SBR fell from 12.24 to 6.13 and the mean full-string QBER rose from 7.98\% to 12.86\%. The latter two trends show reversals at intermediate losses. Because the SBR includes different-basis coincidences, it does not directly give the accidental fraction in the sifted strings.

\subsection{Geometric interpretation of the filter settings}
We use the geometric terms of the optical link budget of Behera and Sinha~\cite{BeheraSinhaLinkBudget}. At $\lambda=810$~nm, take a Gaussian divergence half-angle $\alpha=0.344$~mrad and a receiving aperture of diameter $D_r=50.8$~mm and area $A_r=\pi D_r^2/4$. For range $L$ the geometric transmission is
\begin{equation}
 \eta_{\rm geom}=G_tG_r\left(\frac{\lambda}{4\pi L}\right)^2,\qquad
 G_t=\frac{8}{\alpha^2},\qquad G_r=\frac{4\pi A_r}{\lambda^2}.
\end{equation}
We assume perfect pointing and unit atmospheric, optical and coupling efficiencies. At 6~km the spreading loss is 219.38~dB. Subtracting gains of 78.30 and 105.89~dB leaves 35.19~dB. The measurement used a 35~dB filter on the short link (Table~\ref{tab:distance}). The model supplies a geometric comparison only.
\begin{table}[H]\centering\small
\caption{Modelled geometric loss at seven ranges and the nearest nominal attenuation setting used in the short-link experiment. Filter attenuation in dB is ten times the optical density (OD).}\label{tab:distance}
\begin{tabular}{@{}rrrrr@{}}\toprule
Model range & Free-space spreading & Modelled geometric & Filter & Nominal filter\\
(km) & loss (dB) & loss (dB) & OD & loss (dB)\\\midrule
0.20 & 189.84 & 5.64 & 0.5 & 5\\
0.50 & 197.79 & 13.60 & 1.3 & 13\\
1.00 & 203.81 & 19.62 & 2.0 & 20\\
1.50 & 207.34 & 23.15 & 2.3 & 23\\
2.00 & 209.84 & 25.64 & 2.6 & 26\\
3.00 & 213.36 & 29.17 & 3.0 & 30\\
6.00 & 219.38 & 35.19 & 3.5 & 35\\
\bottomrule\end{tabular}
\end{table}

\section{Timing calibration and full-string error rates}\label{app:processing}
\subsection{Detector delays and a common gate}
The speed survey covered nine sessions. We estimated detector delays from 72 additional acquisitions, separate from the 160 reported in Table~\ref{tab:speed}. We compared candidate integer shifts of the pulse indices at the stations and selected the shift giving the clearest coincidence peak. We used this shift both for the time references and for the boundaries of corresponding blocks. The four internal cuts fall half a pulse period before pulses 5, 9, 13 and 17 on the reference clock. The first and last blocks extend to the available file edges.

For each calibration acquisition we measured the peak delay $\tau_{bij}$ for Alice channel $i$ and Bob channel $j$ in each block $b$. We fitted
\begin{equation}
  \tau_{bij}=C_b+d_{Bj}-d_{Ai},\qquad
  \sum_i d_{Ai}=\sum_j d_{Bj}=0.
\end{equation}
A reweighted least-squares fit reduced the influence of outlying peaks. The two zero sums set the time origins at the stations. We averaged the resulting channel delays within each session and subtracted the resulting constants from the respective time tags before matching. This leaves a single centre $C_b$ to track in each measurement block.

We pooled the corrected time differences from all 16 channel pairs in 100~ps bins between 30 and 110~ns. We found the five consecutive bins with the largest sum and took the central bin as the peak location. We estimated a local baseline from bins 15 through 20 on either side and calculated a baseline-subtracted centroid over the central 25 bins. This centroid set $C_b$ in Eq.~\eqref{eq:gate}. The histogram bin width is one tenth of the coincidence width. The gate uses the same boundaries for all corrected channels. The observed bit errors do not enter this choice.

\subsection{Timing and averaging for the basis comparison}\label{app:basistiming}
We applied the same 1~ns gate and one-to-one matching rule to all 36 recorded acquisitions. For the conventional settings we used the channel delays recorded for each session. For the tomography-based settings we estimated the delays from 39 separate calibration acquisitions across three sessions. We excluded seven calibration records with at least one fitted delay exceeding 3~ns in magnitude before averaging within each session. Using per-session channel medians from all 39 instead changed the group means by less than 0.032~kbit/s in rate and 0.009 percentage points in QBER.

For each acquisition we divided the sifted count by 20~s and evaluated the QBER over the full string. In conventional run~5 on 30 October, Bob's count rate fell to the dark-count level after about 11~s. We retained this acquisition with its full 20~s duration. It accounts for the larger QBER spread in that group.

In row order, the conventional groups used runs 17--19 and 26--28, then 29, 33 and 35--38 (2 November), then 1--6 (30 October). The compensated groups used 48--52 and 58 (30 August), 126--127 and 129--132 (1 September), and 179--181 and 184--186 (3 September).

\subsection{Calibration of the attenuation series}
We applied one set of eight channel delays per session. For the first four sessions, the mean delays from acquisitions 1--18, 19--27, 28--42 and 43--51, respectively, reproduce the recorded values to the nearest picosecond. For the fifth, the mean from 52--60 reproduces the delays used for all of 52--66, including the six 35~dB measurements. Calibration and evaluation thus overlap in the attenuation series. This differs from the separate calibration sample in the outdoor speed survey.

\subsection{Computing the full-string QBER}
In the recorded logical convention, H and D carry bit 0, and V and A carry bit 1. We count a disagreement whenever the two logical bits in a sifted pair differ. Every accepted same-basis pair contributes to the denominator, including accidental coincidences.

For acquisition $i$, let $n_i$ be the number of sifted bits and $e_i$ the number of disagreements. Table~\ref{tab:speed} reports acquisition means and pooled QBERs. For a group of $M=20$ acquisitions, the mean gives each acquisition equal weight, while the pooled value gives each bit equal weight. Expressed in percent, they are
\begin{equation}
 \overline{Q}=\frac{100}{M}\sum_{i=1}^{M}\frac{e_i}{n_i},
 \qquad Q_{\mathrm{pool}}=100\,\frac{\sum_{i=1}^{M} e_i}{\sum_{i=1}^{M} n_i}.
\end{equation}
For the H/V and D/A columns we take both sums in $Q_{\mathrm{pool}}$ over the indicated basis only. The combined value uses both bases. In the fastest group the 20 error fractions average to 8.14\%. Pooling 679,320 disagreements among 8,274,040 sifted bits gives 8.21\%. The QBER bars in Fig.~\ref{fig:speed} describe the spread of the individual error fractions. The pass comparisons use the last acquisition's QBER minus the first acquisition's QBER, in percentage points.

\section{Acquisition groups}\label{app:runlist}
We matched 3,195 encoder readings to the 160 September acquisitions, including each start and excluding each end. The endpoint analysis uses complete passes. For example, the 7.91~mm/s excerpt ends at run~112, while the full pass ends at 113. Run~16 contributes only to the survey. Session~9 supplied runs 223--226 and 231--233.
\begin{table}[H]\centering\small
\caption{September survey by mean speed. Each comma-separated interval is one pass, with both endpoints included. Parentheses give the number of acquisitions in each calibration session. Bold entries identify the excerpts in Fig.~\ref{fig:angle}.}
\label{tab:passes}
\begin{tabular*}{\linewidth}{@{\extracolsep{\fill}}rlcl@{}}\toprule
Mean speed (mm/s)&Recorded pass intervals&Plotted interval & Session (count)\\\midrule
3.49 &183--197, 198--202 & --- & 8 (20)\\
5.66 &163--172, 173--182 &\textbf{173--182} & 7 (20)\\
7.14 &123--132, 133--142 & --- & 6 (20)\\
7.91 &100--101, 105--113, 114--122 &\textbf{105--112} & 5 (20)\\
9.00 &69--77, 80--86, 88--91 & --- & 4 (20)\\
10.67 &45--51, 53--60, 61--65 & --- & 3 (20)\\
12.59 &21--26, 27--32, 33--37, 231--233 &\textbf{22--26} & 2 (17), 9 (3)\\
15.86 &1--4, 5--6, 7--10, 11--15, 16, 223--226 &\textbf{1--4} & 1 (16), 9 (4)\\\bottomrule
\end{tabular*}
\end{table}

For 18 November we matched motor intervals to both taggers' start times, using controller elapsed time to resolve the hour. Timing alone identified 41 distinct acquisitions. We averaged the 819 live encoder readings first within acquisitions and then across them. Motion was unverified in the other 25 records.

Table~\ref{tab:loss} and Fig.~\ref{fig:loss} use runs 28--33 (5~dB), 45 and 48--51 (13~dB), 52--55 and 59--60 (20~dB), 20, 22, 24 and 37--39 (23~dB), 2--3, 5 and 7--9 (26~dB), 10, 12 and 14--17 (30~dB), and 61--66 (35~dB). At 23~dB we used the session~2 delays for runs 20, 22 and 24 and the session~3 delays for runs 37--39.

\begingroup
\fontsize{8.75}{10.05}\selectfont
\let\oldbibliography\thebibliography
\renewcommand{\thebibliography}[1]{\oldbibliography{#1}\raggedright\setlength{\itemsep}{1.2pt}\setlength{\parskip}{0pt}}
\bibliographystyle{unsrt}
\bibliography{references}
\endgroup
\end{document}